\documentclass[alpha-refsdoi]{wiley-article}

\usepackage{color}
\usepackage{ulem}
\usepackage{amsmath}
\usepackage{upgreek}

\usepackage{siunitx}
\usepackage{parskip}
\usepackage{times}
\usepackage{caption}
\usepackage{subcaption}
\usepackage{comment}
\usepackage{xurl}
\usepackage{hyperref}
\usepackage{xr}
\usepackage{cleveref}
\usepackage{lineno}
\papertype{Original Article}
\paperfield{Journal Section}

\title{From a Moist Front to the BSISO Gyre: Adjustment toward Weak Temperature Gradient Balance}

\abbrevs{BSISO, Boreal Summer Intraseasonal Oscillation; OLR, Outgoing Longwave Radiation; JJAS, June-July-August-September; WTG, Weak Temperature Gradient.}

\author[1,2\authfn{1}\authfn{2}]{Parag Shende}
\author[1,2\authfn{1}\authfn{2}]{Jai Sukhatme}

\contrib[\authfn{1}]{Equally contributing authors.}

\affil[1]{Centre for Atmospheric and Oceanic Sciences, Indian Institute of Science, Bengaluru, Karnataka-560012, India}
\affil[2]{Divecha Centre for Climate Change, Indian Institute of Science, Bengaluru, Karnataka-560012, India}

\corraddress{Parag Shende, Centre for Atmospheric and Oceanic Sciences, Indian Institute of Science, Bengaluru, Karnataka-560012, India}
\corremail{paragshende@iisc.ac.in}

\presentadd[\authfn{2}]{Centre for Atmospheric and Oceanic Sciences, Indian Institute of Science, Bengaluru, Karnataka-560012, India}

\fundinginfo{Parag Shende acknowledges Ministry of Education (MoE), Government of India and Grantham Fellowship for supporting his Ph.D.}

\runningauthor{One}

\begin{document}
\maketitle
\begin{abstract}

The initiation of the boreal summer intraseasonal oscillation (BSISO) is examined with an emphasis on the development of the equatorial moist envelope preceding the northward propagating gyre. The first coherent intraseasonal signal appears near the East African highland and coastal regions as a thermodynamically imbalanced disturbance. As it develops eastward across the Indian Ocean, this mixed rotational divergent circulation, with pronounced eastward and westward propagating components, undergoes moisture loading and progressively approaches weak temperature gradient (WTG) balance. A persistent, vertically tilted non-WTG front delineates this precipitating moist zone from the large-scale non-precipitating circulation associated with the preceding BSISO cycle. Moreover, as the envelope matures, the rotational and divergent winds reorganize from a locally aligned, moisture transporting configuration to an approximately orthogonal, convergent rotational circulation. When mature, away from the frontal transition zone, both circulation regimes are largely WTG balanced in the free troposphere. The mature envelope subsequently gives rise to a cyclonic BSISO gyre that propagates northward, while an eastward extension continues downstream, both of which are constrained by WTG balance. These results suggest that BSISO initiation involves the progressive moist adjustment of a mixed rotational divergent circulation toward a WTG constrained slow manifold, with the adjustment organized around a persistent, vertically tilted non-WTG front.

\keywords{BSISO, Weak Temperature Gradient Balance, Rotational-Divergent Circulation, Frontal Structure}
\end{abstract}

\section{Introduction}




Intraseasonal oscillations (ISOs) are a primary mode of variability in the tropical atmosphere that involve a complex interplay between large-scale convection and circulation fields and exhibit marked seasonality as well as regional diversity \citep{serra2014tropical}. 
During boreal summer, the most prominent intraseasonal mode is the so-called Boreal Summer Intraseasonal Oscillation \citep[BSISO, ][]{lau1986aspects, jiang2004structures,kikuchi2021boreal} which is an important component of the Asian summer monsoon system \citep{ding2007variability}.  
The time period of BSISO is between 30 to 70 days within which alternating convective (moist) and suppressed (dry) atmospheric conditions are observed \citep{wang1990synoptic, kikuchi2021boreal}. 
The BSISO consists of coupled circulation and convective anomalies which originate in the western equatorial Indian ocean (WEIO), where convective anomalies propagate eastward, these anomalies strengthen till about 80$^{\circ}$E after which they branch into a northward propagating gyre over the Indian landmass and an eastward propagating signal over the Maritime Continent followed by weaker northward propagation over the western Pacific Ocean \citep{kemball2001equatorial,lawrence2002boreal,adames2016seasonality,singh2020tracking,lau1986aspects, wang1990synoptic}. 

The northward movement of the BSISO gyre from the central equatorial Indian Ocean to the Arabian Sea and over the Indian landmass has received a lot of attention given the role it plays in the modulation of the Indian monsoon by influencing active-break cycles, monsoon onset, formation of synoptic depressions, etc. \citep{rajeevan2010active,prasanna2012moist,karmakar2019relation,karmakar2021influence,hunt2022non, lau1986aspects}. This poleward propagation has been interpreted in terms of vorticity generation via the interaction of intraseasonal convection anomalies with the monsoon background flow \citep{jiang2004structures} as well as the advection of background moisture by the anomalous flow and advection of moisture anomalies by the mean flow in different stages of the BSISO \citep{jiang2004structures, adames2016seasonality, ghatak2025northward, chen2021diversity}. The eastward extension that spreads from the central Indian Ocean to the Maritime Continent is often interpreted in terms of a Kelvin wave \citep{kemball2001equatorial, chen2021diversity} as a Gill-type response to tropical heating \citep{gill1980some}.

A relatively less explored aspect of the BSISO life-cycle is the formation of the equatorial moist envelope from which the northward propagating gyre and eastward extension emerge. Some work in this context includes, for example, a potential-vorticity perspective that suggests an upper level influence on surface flow in the initiation of the BSISO \citep{seo-song}, the identification of the African coast and the western Indian Ocean as key players in the transition from active to suppressed phases of the BSISO \citep{jiang-li} as well the role of topography in triggering intraseasonal oscillations in the Western Indian Ocean \citep[especially in the context of the Madden-Julian Oscillation, ][]{hsu-lee}. 
Characterizing this developmental stage of the problem rather than the subsequent propagation of the established gyre is the focus of the present study. This is also a moisture budget problem, i.e., before the mature gyre develops, column moisture must accumulate and be maintained against precipitation and other losses. Whether this moisture loading primarily reflects horizontal redistribution, vertical advection, or changes in the circulation as the envelope develops is an important part of the initiation problem.

In addition to moisture and vorticity dynamics, from a thermodynamic perspective, it has been noted that large-scale tropical circulations tend to be in a state of weak temperature gradient (WTG) balance \citep{sobel2001weak,mayta2024stirring}. 
This simplification of thermodynamic equation where tendency and horizontal advection are neglected results in a balance between vertical advection of temperature and diabatic heating \citep{sobel2001weak,raymond2015balanced, adames2019scale}. 
The suppression or rapid adjustment of fast buoyancy related degrees of freedom under WTG motivates a tropical slow manifold description \citep{raymond2015balanced,adames2019scale}, and there has been theoretical interest in quantifying the modes allowed on this manifold with prognostic moisture playing a central role in the dynamics  \citep{SM2012,sobel2013moisture,adames2016mjo,adames2022}.
Systems that satisfy WTG balance and where moisture anomalies dominate the moist static energy budget and are closely tied to precipitation anomalies are called moisture modes \citep{maloney-adames,ahmed-neelin, mayta2024stirring}. Indeed, once established, the poleward moving BSISO gyre has many characteristics of a moisture mode, with convection and column moisture being closely coupled and moisture advection playing a central role in its evolution \citep{ghatak2025northward}. This requires a coherent moist and rotational circulation and immediately leads to the question of how an initially weak equatorial disturbance becomes moisture loaded, develops substantial rotational and divergent flow, and acquires the thermodynamic constraint associated with WTG balance.

Keeping the aforementioned issues regarding the development of the moist envelope in mind, 
after describing our methods and establishing a reference BSISO life-cycle (Sections 2 and 3) we proceed to 
identify the earliest moist precursor of the BSISO, diagnose its rotational/divergent components and propagation characteristics and quantify how horizontal and vertical moisture advection build and maintain the moist envelope (Section 4). We then put forth the systematic adjustment of the unbalanced precursor to a WTG balanced state. The analysis reveals that the adjustment is not spatially uniform but is organized around a persistent, vertically tilted thermodynamic/precipitation front (which is out of WTG balance) separating two large-scale circulation regimes. We document the propagation and structure of this "non-WTG" front and show that once the envelope matures, most of the free-tropospheric circulation lies close to a WTG-constrained slow manifold, from which the rotational BSISO gyre and eastward extension emerges (Section 5). Finally, Section 6 summarizes and discusses the results.

\section{Methods}



This work utilizes the NOAA Outgoing Longwave Radiation (OLR) product at 2.5 $^{\circ}$ \citep{liebmann1996description} for identification of BSISO using its convective signature. Dynamical and thermodynamical fields of interest (like zonal velocity, meridional velocity, vertical velocity, specific humidity, temperature, etc.) are obtained from ERA5 dataset \citep{hersbach2020era5} at 19 levels from 1000 hPa to 100 hPa (at every 50 hPa). Single level fields used for performing moisture budget (like shortwave, longwave at top of the atmosphere and surface, sensible heating and latent heating) are also obtained from ERA5. The 0.25 $^{\circ}$ horizontal resolution of ERA5 fields is re-gridded to 1 $^{\circ}$.  All fields used in the analysis are daily averages (OLR dataset is available at daily temporal resolution and ERA5 fields are obtained at 6 hourly temporal resolution which are then daily averaged). The analysis period is 1980 - 2020 (41 years).

We follow the methodology and algorithm of \citep{ghatak2025northward} for pre-processing of fields and identification of BSISO. For each year we construct a daily background field (annual cycle) which is the sum of first three harmonics of a year and the yearly mean. This constitutes the low frequency background in our analysis. This background field is subtracted from daily values to obtain daily anomalies. The daily anomalies are then filtered in time using a Fourier filter of bandwidth of 25-70 days to obtain the intraseasonal component. The bandwidth of 25-70 days was specifically chosen so as to minimise the impact of boreal summer Quasi Biweekly Oscillation \citep[QBWO;][]{BSG} in our analysis. This pre-processing is done for every field at each grid point for all the days. The intraseasonal component of OLR thus obtained is used to identify the BSISO events.   

There is diversity in the propagation characteristics of BSISO \citep{chen2021diversity,ghatak2025northward, wei2022western}. In this work, we focus on the initiation of BSISO events that show significant northward propagation. To this end we choose two boxes, one in the central equatorial Indian ocean (CEIO; 70$^{\circ}$ E - 90 $^{\circ}$ E and 0$^{\circ}$ N - 5 $^{\circ}$ N) and one over central north India (CNI; CEIO; 70$^{\circ}$ E - 90 $^{\circ}$ E and 17.5$^{\circ}$ N - 22.5 $^{\circ}$ N). The CEIO box was chosen as this is the approximate longitude where the northward propagation of BSISO begins and it is also the site of maxima in intraseasonal OLR variance \citep{salby1994intraseasonal, lawrence2002boreal, seo-song} (the two boxes are plotted in Figure \ref{fig:olr_pwat_winds_lifecycle}a). Box averaged intraseasonal OLR anomalies are calculated for the CEIO and CNI which gives us a time series of 41 years for these two boxes. The standard deviation of CEIO box ($\upsigma_{\textnormal{CEIO}}$) is 18.08 W/m$^{2}$ and that of CNI box ($\upsigma_{\textnormal{CNI}}$) is 11.79 W/m$^{2}$. A BSISO event is identified when the box averaged intraseasonal OLR anomaly in CEIO box falls below -1*$\upsigma_{\textnormal{CEIO}}$ and achieves a minima and within next 20 days the box averaged intraseasonal OLR anomaly of CNI box falls below -1*$\upsigma_{\textnormal{CNI}}$ and achieves a minima. The day of minima in CEIO box is designated as Day 0.  Subsequently, the days preceding Day 0 are the Lag days and those succeeding are the Lead days. This Day 0 should fall between 20$^{\textnormal{th}}$ May and 10$^{\textnormal{th}} $ October. We have identified 61  events of BSISO in the 41 years considered here. Identification of Day 0 helps us construct composite of various fields (their intraseasonal anomalies) by centering a window of Lead-Lag days on Day 0 and then averaging over events to obtain a composite of the field. The criteria used are quite strict and while this affects the sample size, it has the advantage of capturing well developed strong BSISO events. In fact, as noted, we obtain 61 BSISO events, and we present results which are statistically significant at 95$\%$ level using student's t-test. 



Further, once the BSISO events are identified, to isolate their large-scale eastward propagating component, we filter the relevant fields in the wavenumbers 1-5 bandwidth. Similarly, for the large scale westward propagating signal typically associated with rotational gyres which have northward propagation, we filter the relevant fields in wavenumber -1 to -10. To distinguish between the different types of filtering used in this paper, we denote the intraseasonal filtered anomaly (only frequency filtered) by a prime ($\phi'$ for arbitrary field $\phi$) and eastward and westward filtered (both frequency and wavenumber filtering) by a subscript ($\phi'_{EW}$, $\phi'_{WW}$ respectively). The time bandwidth of filtering is same throughout so as to restrict attention to intraseasonal 25-70 day variability. The wavenumber criteria chosen for EW, WW captures the majority of power present in convective signal (OLR variance) of these low frequency modes \citep[see the MJJASO spectra in Figure 2 of ][]{lawrence2002boreal}. It is useful to note that these wavenumber filtering criteria overlap with those traditionally used to isolate large-scale convectively coupled equatorial Kelvin and Rossby waves \citep{wk1999, nakamura2022convective}. Hence, we anticipate that the eastward and westward propagating signals should have some characteristics of these waves. 



Typically, the validity of WTG balance is assessed by selecting a region of interest and making a scatterplot between the diabatic heating anomaly and cooling by vertical motion \citep[see, for example,][]{adames2021,mayta2022westward}. Instead, we intend to obtain a complete spatiotemporal picture of balance. 
The weak temperature gradient balance  can be written \citep{mayta2022westward} as,
\begin{equation}
    \omega \frac{\partial s}{\partial p} = Q_{1},
    \label{wtg_equation}
\end{equation}
where, $\omega$ is pressure vertical velocity, $s$ is the dry static energy and $Q_{1}$ is the diabatic heating. Vertically integrating from top to bottom of atmosphere and then filtering in ISO bandwidth, Equation \ref{wtg_equation} gives, 
\begin{equation}
    \langle \omega \frac{\partial s}{\partial p}\rangle' = \langle Q_{1} \rangle'.
    \label{v_avg_wtg}
\end{equation}
Here, $\langle Q_{1} \rangle'$ denotes the column diabatic heating and following \cite{yanai1973determination, mayta2022westward} this is given by $\langle Q_{R} \rangle' + SH' + L_{v}P$', where $\langle Q_{R} \rangle'$ is column integrated radiative flux (both longwave and shortwave), $SH$ is sensible heat flux, $L_{v}$ is latent heat of vaporization and $P$ is precipitation. Note that angle operators throughout this work implies vertical integration. Furthermore, to obtain a vertically resolved diagnosis of WTG, we follow \cite{wolding2016vertically} and rewrite Equation \ref{wtg_equation} as (after ISO filtering),
\begin{equation}
    \omega_{Q}' = \left( \frac{Q_{1}}{\frac{\partial s}{\partial p}} \right)'
\end{equation}
This gives the diabatic vertical velocity ($\omega_Q$) which is the component of total vertical velocity ($\omega$) exactly balanced by diabatic heating. Here, we determine diabatic heating $Q_{1}$ as material derivative of dry static energy \citep[$Q_{1} = \frac{Ds}{Dt}$;][]{snide2022role}. If the vertical velocity ($\omega$) and diabatic vertical velocity ($\omega_{Q}$) are close, we can conclude that WTG balance is valid \citep{wolding2016vertically}.

Hence, we analyze the correspondence between the LHS and RHS of Equation \ref{v_avg_wtg} to gauge how valid WTG balance is in horizontal spatial maps and between $\omega_{Q}'$ and $\omega'$ to check WTG validity in any vertical cross section of interest. To facilitate in the comparison of these fields, we use the following deviation metric,
\begin{equation}
    D_{WTG} (a, b) = \frac{|a - b|}{|a| + |b|},
    \label{deviation_metric}
\end{equation}
Being a positive scalar, a magnitude near zero for this metric means WTG holds accurately while larger values indicate deviation from balance. As the deviation metric is a spatiotemporal field, we obtain horizontal spatial maps by plotting $\textnormal{D}_{\textnormal{WTG}} (\langle \omega \partial_{p} s\rangle', \langle Q_{1} \rangle')$ and for vertical cross sections we use $\textnormal{D}_{\textnormal{WTG}} (\omega_{Q}', \omega')$.

\section{The BSISO life-cycle}

\begin{figure}
    \centering
    \includegraphics[width=1.\linewidth]{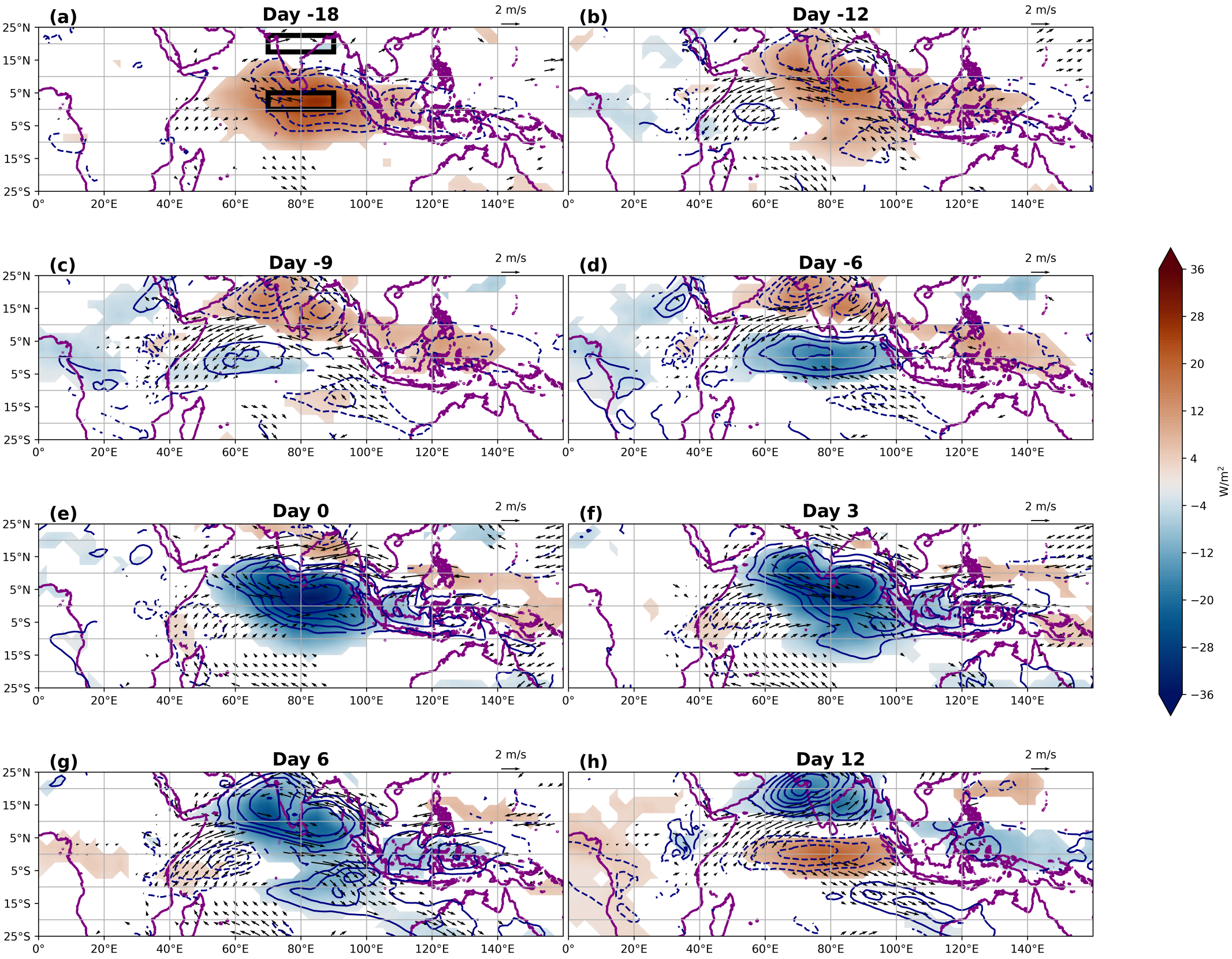}
    \caption{The phase evolution of a BSISO cycle. The colours denote OLR (in W/m$^{2}$), contours depict the column water vapour (in kg/m$^{2}$, contoured at 0.75 kg/m$^{2}$ interval with solid lines denoting positive anomaly from 0.75 kg/m$^{2}$ till 6.0 kg/m$^{2}$; dashed lines denote negative anomaly from -0.75 kg/m$^{2}$ till -6.0 kg/m$^{2}$ with zero contour omitted) and the quivers denote the wind anomaly at 850 hPa level. All fields shown are anomalies and are plotted at 95$\%$ significance. The days depicted are composite lead-lag as mentioned in the text with negative day signifying lag and positive numbers correspond to lead days. The two black boxes in (a) denote the CEIO (south) and CNI (north) boxes as mentioned in the text.}
    \label{fig:olr_pwat_winds_lifecycle}
\end{figure}

As a point of reference, here we depict the BSISO life-cycle over a period of approximately 40 days. Day 0 is defined as per the convention described in the Methods section, and we show the evolution of OLR, column water vapour (CWV) and the 850 hPa horizontal flow anomalies in Figure \ref{fig:olr_pwat_winds_lifecycle}. On Day 0 the moisture laden signal (large negative OLR anomaly) is situated geographically to the south of India. From here onward, a rotational gyre is seen to move northward (anticyclonic and cyclonic in the two phases of a complete cycle) while an eastward extension travels over the Maritime Continent, West and Central Pacific Ocean. Over a complete single phase of the BSISO cycle, the composite shows a systematic eastward movement of OLR, CWV and wind anomalies along the equator from the African coast to the equatorial Indian Ocean, followed by northward propagation and further eastward extension. This life-cycle has been noted in numerous studies with details such as the tilt of the vortex over the Arabian Sea, the nature of the eastward extension, the interaction of vorticity and moisture dynamics being responsible for its northward movement across the Indian landmass and weaker poleward propagation over the western Pacific Ocean \citep{lawrence2002boreal,kemball2001equatorial,jiang2004structures,adames2016seasonality,singh2020tracking,ghatak2025northward, jiang-li}. 

The phase evolution of BSISO as discussed above is readily seen in Figure \ref{fig:olr_pwat_winds_lifecycle}. Here, we observe a well developed dry phase (positive OLR anomalies) to the south of India over the equatorial Indian Ocean (Day -18), following which we see an accumulation of moisture off the east coast of Africa by Day -12. In succeeding days, convective anomalies strengthen along with further accumulation of moisture (Day -9 to Day -6). This strengthening of the moist feature is accompanied by eastward propagation along the equator till its center sits at about 75$^{\circ}$E along with the development of cyclonic rotation (Day -6). Simultaneously, we observe a strengthening of lower tropospheric north-easterlies that are present off the coast of Africa on Day -18. As the moist envelope develops, the mature anticyclonic dry phase propagates northward over the Arabian Sea and Indian landmass. The moist envelope matures by Day 0 and is characterized by a large cyclonic circulation over the equator. In following days, this splits into a northward propagating cyclonic gyre which progresses over Indian landmass and an eastward propagating signal (seen over Maritime Continent on Day 6). We also observe a cyclonic moist system south of the equator (visible on Day 3, east of 80$^{\circ} $E), but it is convectively weaker than the northern gyre. The southern hemisphere gyre also moves poleward (Day 6), but its extent is smaller than the northern gyre and it gradually dies out (Day 12) (see also Figure 2 of \cite{jiang2011vertical}). 

The northward movement of the moist cyclonic gyre is followed by development of an anticyclonic gyre over equator south of Indian subcontinent, which signals the start of a new BSISO cycle. This new dry phase also starts off the east coast of Africa and propagates eastward, thus mirroring the development of the moist envelope. In fact, there is a fair degree of symmetry in the two phases which can be seen by comparing the periods from Day -18 to Day 0, and Day 0 to Day 12. We clearly see the northward movement of the dry anticyclonic and convective cyclonic system in these two periods, respectively. 
The nature of the emergent signal off of the African coast, the processes involved in moisture accumulation and the formation of a rotational circulation as well as the character of the eastward extension will be discussed in detail in the following sections. 

\section{Emergence and formation of the equatorial moist envelope}

\subsection{Earliest signal near the African coast}

\begin{figure}
    \centering
    \includegraphics[width=1.\linewidth]{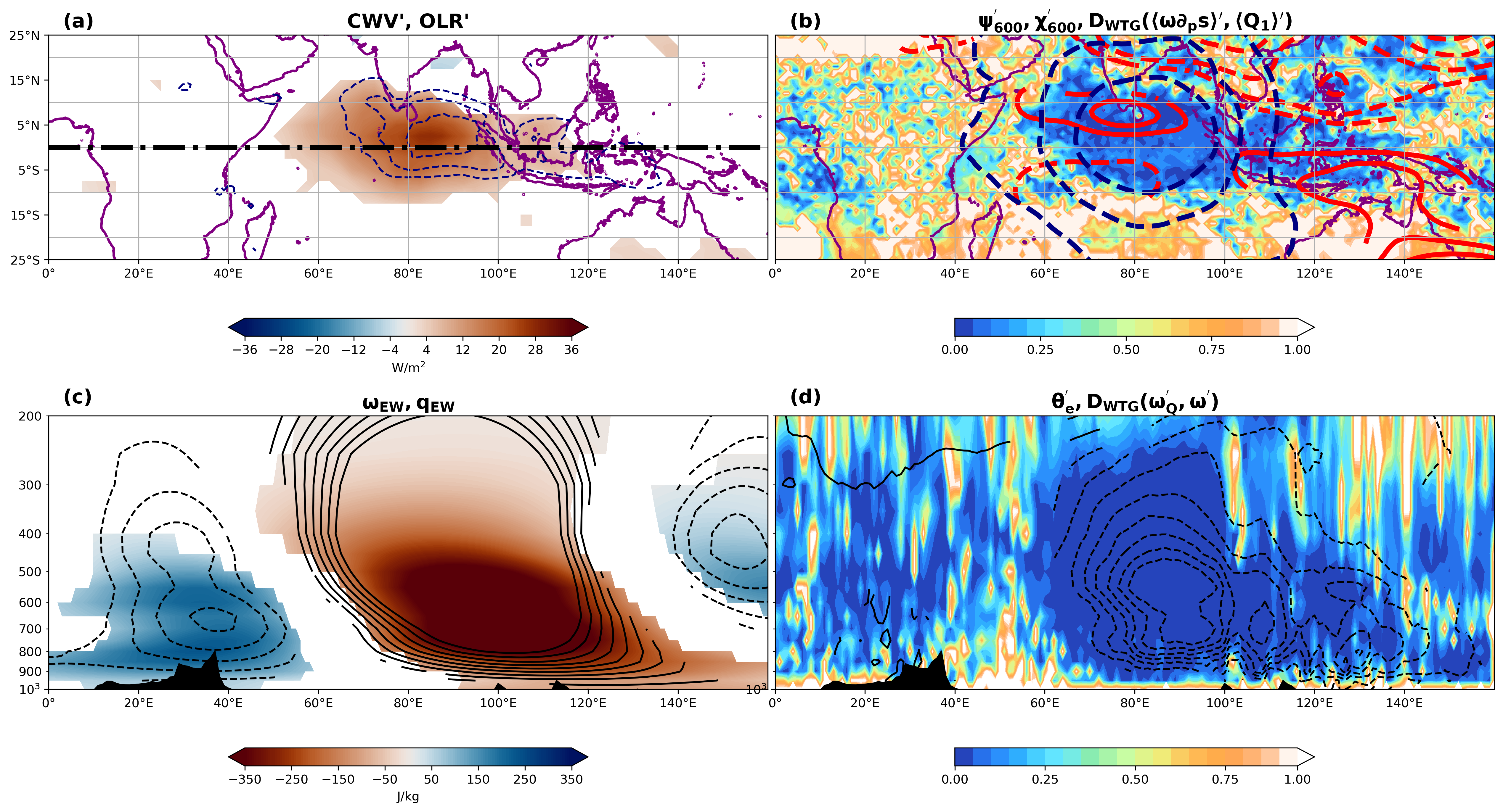}
    \caption{For Day -18, plot shows (a) column water vapour (in kg/m$^{2}$ contoured at 0.75 kg/m$^{2}$ interval with solid lines denoting positive anomaly from 0.75 kg/m$^{2}$ till 6.0 kg/m$^{2}$; dashed lines denote negative anomaly from -0.75 kg/m$^{2}$ till -6.0 kg/m$^{2}$ with zero contour omitted) and OLR (coloured in W/m$^{2}$); (b) streamfunction ($\psi$ at 600 hPa, red contour, interval of 2.5$\times$10$^{5}$ m$^{2}$/s with solid lines denoting positive anomaly from 2.5$\times$10$^{5}$ m$^{2}$/s to 2.5$\times$10$^{6}$ m$^{2}$/s and dashed lines denoting negative anomaly from -2.5$\times$10$^{5}$ m$^{2}$/s to -2.5$\times$10$^{6}$ m$^{2}$/s, velocity potential ($\chi$ at 600 hPa, navy blue contour, interval of 0.125$\times$10$^{5}$ m$^{2}$/s) with solid lines denoting positive anomaly from 0 to 1.0$\times$10$^{6}$ m$^{2}$/s and dashed lines denoting negative anomaly from 0 to -1.0$\times$10$^{6}$ m$^{2}$/s, and D$_{\textnormal{WTG}}$ ($\langle \omega \partial_{p} s \rangle', \langle Q_{1} \rangle'$)(coloured); (c) EW filtered vertical velocity (in Pa/s, contoured at interval of 5$\times$10$^{-4}$ Pa/s with solid lines denoting downward velocity from 1$\times$10$^{-4}$ Pa/s to 5$\times$10$^{-3}$ Pa/s and dashed lines denoting upward velocity from -1$\times$10$^{-4}$ Pa/s to -5$\times$10$^{-3}$ Pa/s) and EW filtered moisture (multiplied by latent heat of vaporization to obtain J/kg units, coloured) and (d) equivalent potential temperature (in K, contoured at 0.25 K, with solid lines showing positive anomaly from 0.25 K to 2 K and dashed lines showing negative anomaly from -0.25 K to -2 K) and D$_{\textnormal{WTG}}$ ($\omega_{Q}', \omega$') (coloured). In (a), the thick black horizontal line shows the position of the vertical cross sections in (c) and (d), i.e., along equator.}
    \label{fig:moist_envelope_initiation}
\end{figure}


 We begin our analysis on Day -18 --- as observed in Figure \ref{fig:moist_envelope_initiation}a, large positive OLR anomalies on this day indicate that the dry phase of the BSISO is centered on the equatorial central Indian ocean. The large-scale circulation associated with suppressed convection has not yet split into northward and eastward propagating branches and is characterized by aligned OLR and CWV anomalies (Figure \ref{fig:moist_envelope_initiation}a), a rotational signature north of the equator and divergent structure extending over Indian Ocean (Figure \ref{fig:moist_envelope_initiation}b) and is in WTG balance in the free troposphere as the deviation metric is close to zero over this region (Figures \ref{fig:moist_envelope_initiation}b and \ref{fig:moist_envelope_initiation}d). Moreover, as seen Figure \ref{fig:moist_envelope_initiation}c, an equatorial vertical cross section clearly suggests a projection of this signal on to an eastward propagating component. We note that an eastward extension from the central Indian Ocean till 120$^{\circ}$E can be seen in Figure \ref{fig:moist_envelope_initiation}a, and this also projects on the eastward moving filter and is in WTG balance (Figures \ref{fig:moist_envelope_initiation}c,d) --- interestingly, these equatorial sections suggest that the slanted nature of the moisture anomalies on the eastern (about 70$^\circ$E) and western edges (about 140$^\circ$E) of the eastward moving component (Figure \ref{fig:moist_envelope_initiation}c) align with the WTG deviation metric (Figure \ref{fig:moist_envelope_initiation}d). Moreover, as the eastward filter overlaps with the traditional Kelvin wave and MJO spectral bands, features such as the westward tilt with height seen in Figure \ref{fig:moist_envelope_initiation}c are consistent with convectively coupled Kelvin waves \citep{straub-kiladis, nakamura2022convective} 
and the observations of the MJO over the warm pool region \citep{kiladis2005zonal, AW3, adames2014three}. 

With regard to the developing moist phase of the BSISO, we observe signs of moisture accumulation extending from 900 hPa to 400 hPa off of the African coast in Figure  \ref{fig:moist_envelope_initiation}c. The moisture buildup off the coast of Africa initiates in the lower troposphere (about 850 hPa). Clearly, the vertically developing moisture signal has not yet organized into a coherent column integrated moist convective envelope as we do not see the moisture buildup signature (Figure \ref{fig:moist_envelope_initiation}c) reflected in OLR and CWV fields (Figure \ref{fig:moist_envelope_initiation}a). This is also validated by absence of positive equivalent potential temperature anomalies in Figure \ref{fig:moist_envelope_initiation}d. The deviation metric suggests that the nascent moist envelope is not in WTG balance (Figure \ref{fig:moist_envelope_initiation}b) --- in fact, the eastern vanguard of the moist envelope which tilts vertically westward from about 60$^{\circ}$E (Figure \ref{fig:moist_envelope_initiation}d) shows that the free troposphere in this region is significantly out of the WTG balance. At this stage, the location and associated ascent are consistent with a possible role for topographic uplift along the East African highlands. 
This is in line with the noted role of the highlands in the BSISO \citep{jiang-li} and the initiation of MJO \citep{hsu-lee}. Figure \ref{fig:moist_envelope_initiation}c and d, together suggest that the ascending vertical motion is out of WTG balance which is consistent with the role of unbalanced adiabatic motion in MJO initiation in this region \citep{snide2022role}.


\subsection{Mixed rotational-divergent nature}

\begin{figure}
    \centering
    \includegraphics[width=1.\linewidth]{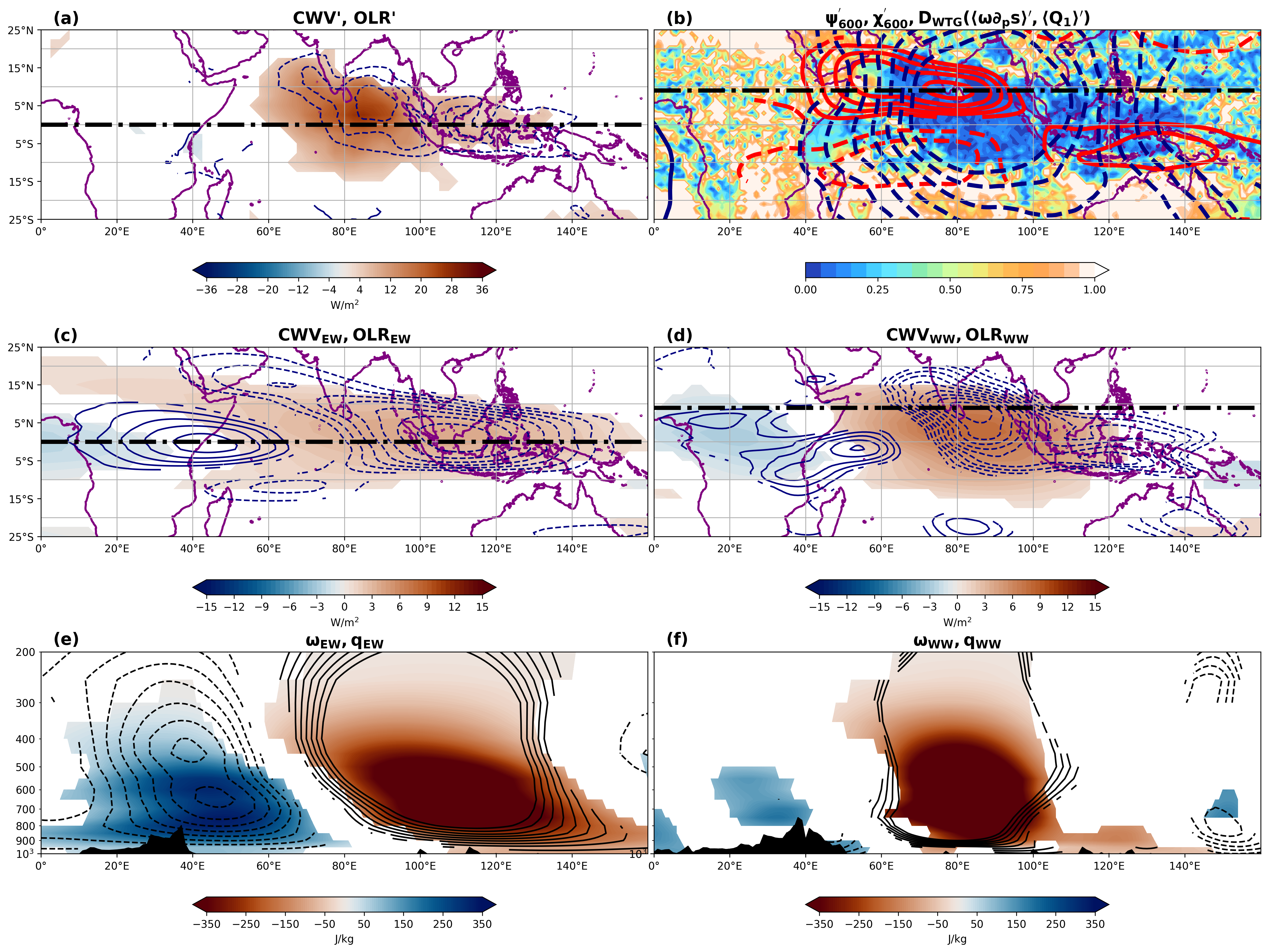}
    \caption{The rotational-divergent and eastward-westward propagating components of BSISO on Day -15. In (a), (c), (d), column water vapour (contours in kg/m$^{2}$) and OLR (coloured, in W/m$^{2}$) for ISO, EW, WW filtering respectively. The contour levels and interval are same for ISO as in Figure \ref{fig:moist_envelope_initiation}a, while for EW (c) and WW(d), the interval is 0.1 kg/m$^{2}$ with solid lines positive anomaly from 0.1 kg/m$^{2}$ to 1.5 kg/m$^{2}$ and dashed lines negative anomaly from -0.1 kg/m$^{2}$ to -1.5 kg/m$^{2}$. The fields in (b) are same as in Figure \ref{fig:moist_envelope_initiation}b with same contour levels and interval and colouring. (e) is similar to Figure \ref{fig:moist_envelope_initiation}c with same contour levels and interval and colouring and (f) is similar to (e) but for EW filtering with same contour levels and interval and colouring. The thick black horizontal line in (a) and (c) (along equator) shows the location of vertical cross section (e) and the one in (b) and (d) (along 9$^{\circ}$N) shows the location of vertical cross section (f).}
    \label{fig:rossby_kelvin_wave_components}
\end{figure}

The mixed rotational and divergent nature along with westward and eastward propagating components of the mature suppressed convection phase (with its eastward extension up to about 140$^\circ$E) and the developing moist envelope (between the equator and 10$^\circ$S from the African coast to about 60$^\circ$E) are shown via an examination of the intraseasonal signal on Day -15 in Figure \ref{fig:rossby_kelvin_wave_components}. There were signs of this on Day -18 itself, but the features like the eastward extension of the dry phase and the moist envelope are further developed by Day -15. Quite clearly, the region of suppressed convection has acquired a pronounced rotational anticyclonic pattern on both sides of the equator (this is in contrast to Day -18, shown in Figure \ref{fig:moist_envelope_initiation}b where the anticyclonic nature of the system was relatively weak, see also Figure S1 and S2 for the rotational and divergent winds on these two days). The off-equatorial gyres are approximately located at 10$^\circ$N,S, with the northern hemisphere gyre centred at $\sim$ 85$^{\circ}$E, while in the southern hemisphere we observe significant rotational winds between 45$^\circ$E and 90$^\circ$E (see also Figure S2). In addition, a rotational flow is also seen in the eastward extension from approximately 100$^\circ$E to 140$^\circ$E near the equator. 

The anticyclonic vortex over the Indian landmass as well as the eastward portion covering the Maritime Continent has a significant westward moving component (Figure \ref{fig:rossby_kelvin_wave_components}d). In fact, the WW filtered column water vapour and the OLR anomalies coincide (Figure \ref{fig:rossby_kelvin_wave_components}d) and the moisture and vertical velocity anomalies are upright in the region from 60$^\circ$E to 100$^\circ$E at 10$^\circ$N, i.e., cutting through the northern hemisphere gyre (Figure \ref{fig:rossby_kelvin_wave_components}f). 

In the region where the moist envelope is developing (from about 40$^\circ$E to 60$^\circ$E just south of the equator), we notice that the streamlines and velocity potential imply rotational and divergent winds that are locally parallel to each other (Figure \ref{fig:rossby_kelvin_wave_components}b). This is also visible in Figure S2 (between 40$^{\circ}$E to 60$^{\circ}$E), for the southern gyre, northeast of Madagascar and for a small portion of the northern gyre from 0$^{\circ}$N to 10$^{\circ}$N over the Horn of Africa. 
As noted, the entire region of suppressed convection is largely in WTG balance, but even though the northern hemisphere streamfunction structure extends northwestward (Figure \ref{fig:rossby_kelvin_wave_components}b), the region west of 60$^\circ$E is not in WTG balance. We notice that in WW filtered plots (Figure \ref{fig:rossby_kelvin_wave_components}d), WTG balance extends till there is a coincidence of OLR and CWV anomalies. The gyre south of equator (Figure \ref{fig:rossby_kelvin_wave_components}b) is weaker in that it has no significant OLR and CWV anomalies (Figure \ref{fig:rossby_kelvin_wave_components}d) as compared to the the northern gyre and as such is also out of WTG balance (Figure \ref{fig:rossby_kelvin_wave_components}b). This asymmetric response of gyres has been noted in previous studies \citep{kemball2001equatorial} and is understood in terms of a Rossby wave response in the presence of a prevailing boreal summer background flow \citep{wang-xie}. The northern hemisphere stream-function over and to the west of the Indian landmass (Figure \ref{fig:rossby_kelvin_wave_components}b) bears a clear resemblance to the divergence forced responses in \cite{sardeshmukh1988generation}, with weaker vorticity response south of equator. Noting the importance of vorticity advection by the divergent flow in their nonlinear shallow water model, it is likely that similar dynamics play a role here. Moreover, as the gyre is in WTG balance, the divergence can be represented by moisture anomalies \citep{sobel2001weak}, thus hinting at the coupling between moisture and vorticity for the mature BSISO gyre. We also note that a clear wedge forms in between the suppressed convection mature portion of the BSISO and the developing moist envelope (extending from 40$^{\circ}$E to 70$^{\circ}$E; 10$^{\circ}$S to 10$^{\circ}$N) which is out of WTG balance --- in fact, there seems to be V-shaped front on the eastern boundary of this wedge. 

With regard to the eastward extension of the suppressed convective region as well as the developing moist envelope, it is evident that the intraseasonal signal over both of these regions has an eastward moving projection (Figure \ref{fig:rossby_kelvin_wave_components}c). 
In contrast with the developing moist envelope, it is striking that the eastward (developed suppressed) region has coherent CWV and OLR anomalies that align with each other, a westward propagating projection and is in WTG balance (Figure \ref{fig:rossby_kelvin_wave_components}a,b,d). The validity of WTG balance in this region suggests that this eastward extension can be more appropriately viewed in terms of the eastward response to a Gill experiment under a WTG constraint \citep{Breth-Sobel}, rather than a dynamical Kelvin wave itself. 
In fact, the eastward filtered CWV anomalies seen in Figure \ref{fig:rossby_kelvin_wave_components}c are reminiscent (especially in the northern hemisphere) of the swallow-tail structure observed in MJO precipitation anomalies \citep{Zhang-ling,AW3}. Thus, the developing moist envelope as well as the mature dry phase have a  mixed rotational-divergent nature and contain pronounced eastward and westward propagating components. 


\subsection{Moisture loading and propagation}


To understand the underlying processes that contribute to the growth and movement of the moist envelope, we perform a moisture budget analysis. The relevant equation reads \citep{adames2018,ghatak2025northward},
\begin{equation}
    \langle\frac{\partial q}{\partial t}\rangle' = - \langle\textbf{v}_{\textnormal{h}} . \nabla q\rangle' - \langle \omega \frac{\partial q}{\partial p} \rangle' - \langle S \rangle' + R,
    \label{moisture_budget}
\end{equation}
where $q$ is the moisture/specific humidity (in kg/m$^{2}$), $\textbf{v}_{\textnormal{h}} $ is the horizontal velocity (in m/s), $\omega$ is the vertical velocity (in Pa/s),$\langle S \rangle$ is vertically integrated moisture sink ($\langle S \rangle = P - E$), $E$ is evaporation (in kg/m$^{2}$), $P$ is precipitation (in kg/m$^{2}$). The term on LHS is moisture tendency and its balanced on the RHS by horizontal advection, vertical advection, moisture sink ($E - P$) and the residual. The vertical integration is done from 1000 to 200 hPa. The filtering is done in the defined BSISO bandwidth. The tendency, horizontal advection and vertical advection terms use centered finite differencing to calculate derivatives and the budget is performed at a temporal resolution of one day. We ascertain that the residual in Equation \ref{moisture_budget} is small which gives us the confidence that the moisture budget performed for BSISO is accurate. Note that we scale the moisture budget equation by a factor of $L_v$, the latent heat of vapourization.

\begin{figure}
    \centering
    \includegraphics[width=1.\linewidth]{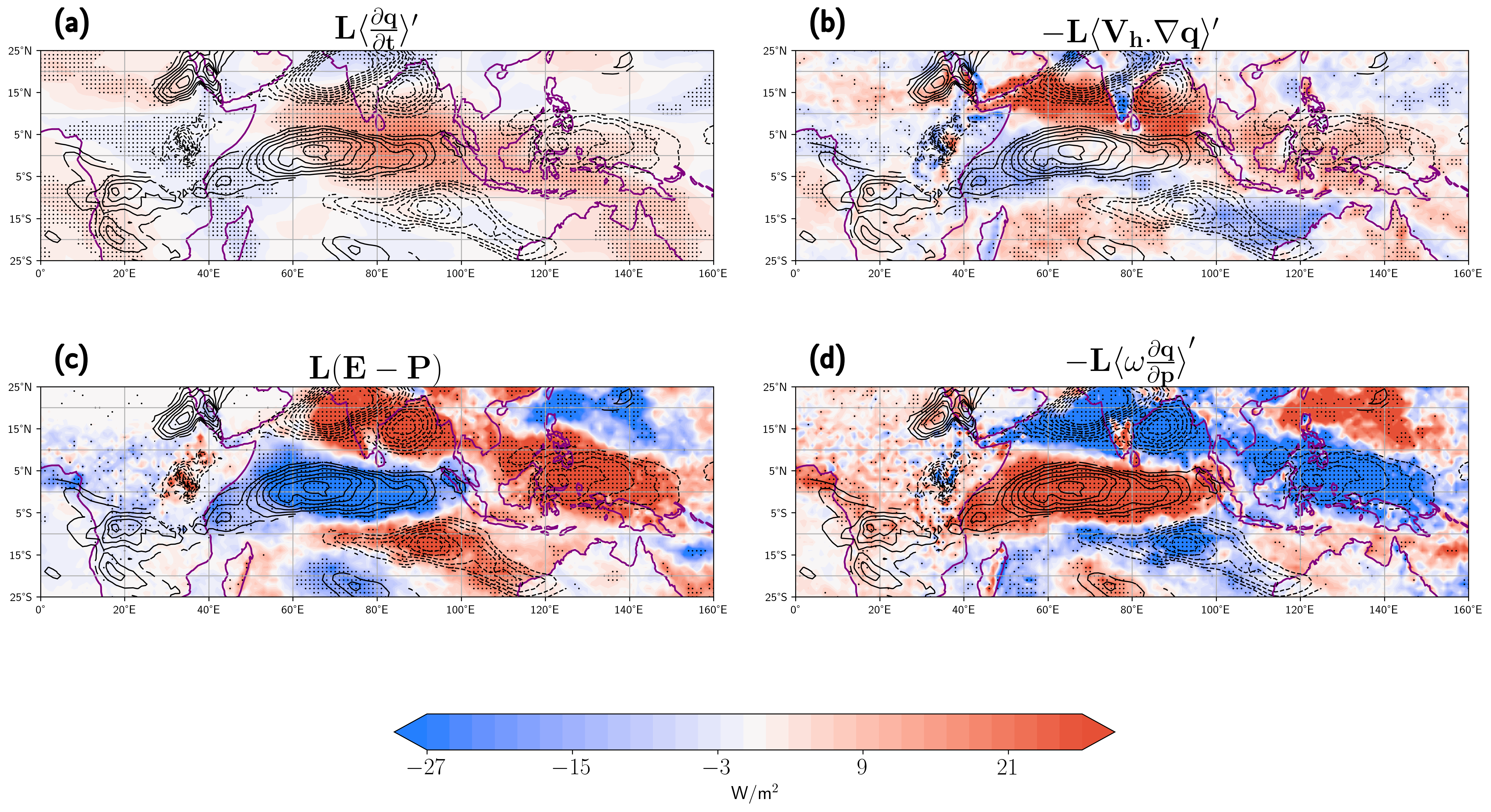}
    \caption{For Day -8, the moisture budget according to Equation \ref{moisture_budget}. The colouring in all the panels show the respective budget term (in W/m$^{2}$). The contours denote column water vapour (in kg/m$^{2}$), with solid lines denoting positive anomaly from 0.25 kg/m$^{2}$ till 3.0 kg/m$^{2}$ and dashed lines denoting negative anomaly from -0.25 kg/m$^{2}$ to -3.0 kg/m$^{2}$. The contour interval is 0.25 kg/m$^{2}$. The budget terms in (a), (b), (c), (d) are stippled at 95$\%$ significance.}
    \label{fig:moisture_budget_-8}
\end{figure}

\begin{figure}
    \centering
    \includegraphics[width=1.\linewidth]{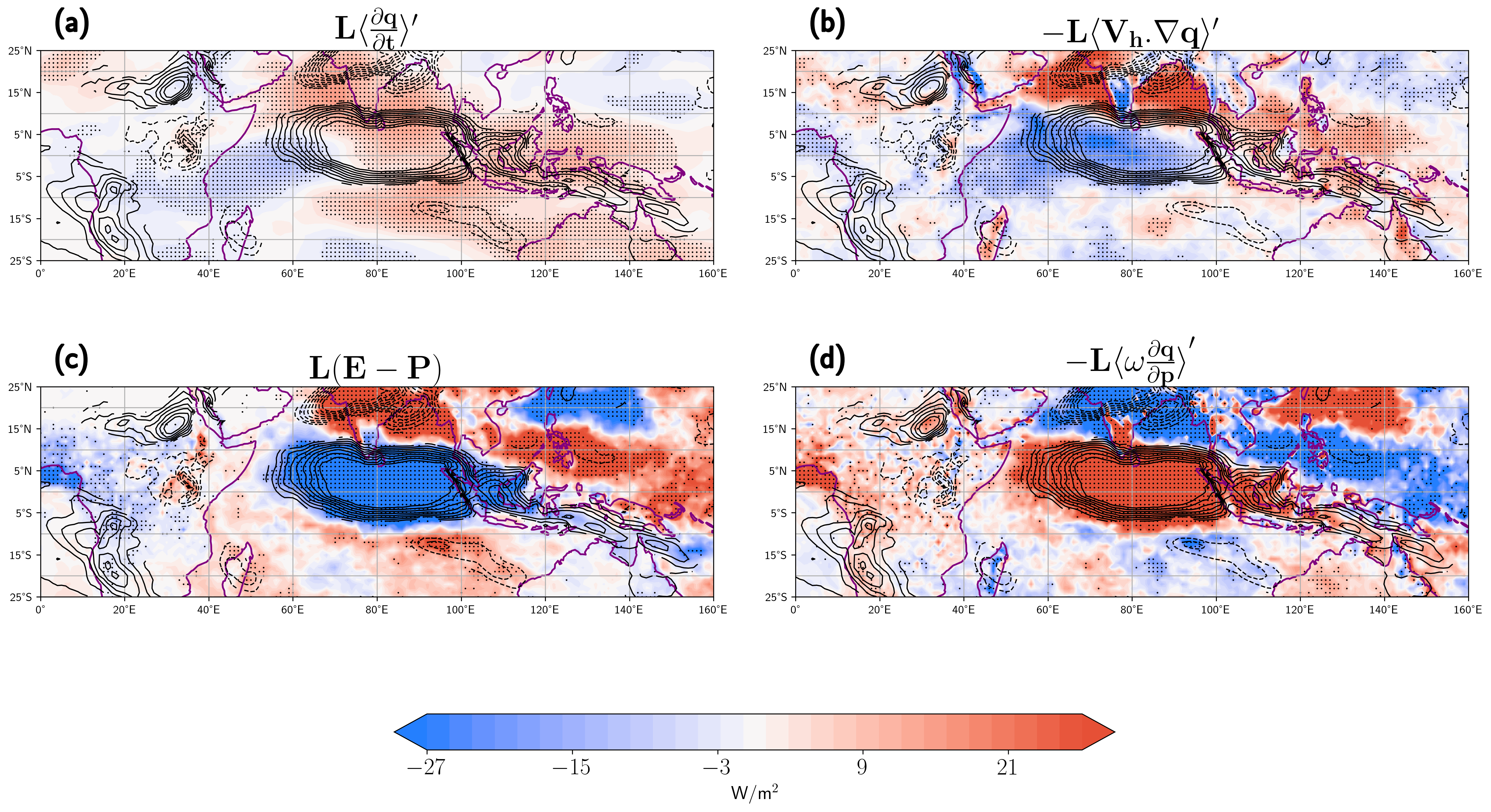}
    \caption{Same as Figure \ref{fig:moisture_budget_-8} but for Day -3.}
    \label{fig:moisture_budget_-3}
\end{figure}

Earlier, we had noted moisture buildup over the western equatorial Indian Ocean off of the African coast by Day -18 (Figure  \ref{fig:moist_envelope_initiation}c). While this is true from Day -20 to Day -16, significant column moisture anomalies appear around Day -15. During this early stage of moisture buildup (for example, Day -18 as shown in Figure S3), 
there exists a positive tendency extending over the western Indian Ocean (Figure S3a). We observe that west of 60$^{\circ}$E, the moistening is due to vertical advection while the eastern part of the positive tendency is due to horizontal advection --- this configuration of moistening in the moist envelope continues till about Day -15, even though significant column moisture have not yet developed. 
In fact, moisture continues to build up in the envelope up to approximately Day -6 after which it is maintained till the mature moist phase is formed on Day 0. The relative roles of all terms in the build-up and maintenance of the moist envelope (when the column moisture is significant) are depicted in Figure \ref{fig:moisture_budget_-8} using Day -8 (similar plots for Days -12 and -10 can be seen in Figures S4 and S5) and Day -3 (Figure \ref{fig:moisture_budget_-3}) as examples, respectively. 

Examining the moisture tendency on Day -8 (Figure \ref{fig:moisture_budget_-8}a), we note that it mainly captures the propagation of the intraseasonal oscillation. When compared to the contours of moisture anomalies, this indicates an eastward movement of the enhanced moisture over the central equatorial Indian Ocean and the maritime continent and a poleward movement of depleted anomalies in the northern hemisphere over the Indian landmass. We also see a depletion of moisture off the African coast at the trailing end of the moist envelope (between 40$^\circ$E and 60$^\circ$E just south of the equator). This large scale pattern is primarily accounted for by horizontal advection (Figure \ref{fig:moisture_budget_-8}b). To examine horizontal advection in more detail, in Figure S6 we show the rotational and divergent winds on Day -8. Clearly, these winds are locally aligned and easterly in character over the western Indian Ocean. While we would expect these anomalous winds acting on the background field to build up moisture over the western Indian Ocean \citep[given the positive equatorial zonal moisture gradient in this region during JJAS, see, for example, Figure 3 of][]{sukhatme2012}, this is offset by the translation of the existing moisture anomaly to the east. On the other hand, the major contributor to the growth of moisture anomalies in the developing moist envelope from about 40$^\circ$E to 90$^\circ$E over the equatorial Indian Ocean is vertical advection (Figure \ref{fig:moisture_budget_-8}d). As anticipated, the buildup is opposed to an extent by $E-P$ as seen in Figure \ref{fig:moisture_budget_-8}c. It is also interesting to note that east of 70$^{\circ}$E, vertical advection contributes to the eastward propagation of the moist envelope (we will return to this in the context of the non-WTG front in the next section). 
This is consistent with MJO moisture budgets which highlight the role of vertical advection in eastward propagation along the equator \citep{AWM}. Overall, a striking pattern of vertical moisture advection emerges in Figure \ref{fig:moisture_budget_-8}d wherein we have a moistening circulation over the developing moist envelope and a large-scale drying Gill-type pattern \citep{gill1980some,Breth-Sobel} extends all the way from the Arabian Sea (with a less pronounced signature in the southern hemisphere) to the Maritime Continent that represents the mature dry phase of the BSISO including its poleward propagating gyre and eastward extension (similar features can be seen in Figures S4 and S5 for Days -12 and -10). 

Figure \ref{fig:moisture_budget_-3} shows the moisture budget on Day -3, i.e., when the envelope enters a phase of maintaining the built up moisture. The tendency (Figure \ref{fig:moisture_budget_-3}a) again indicates equatorial eastward and a more pronounced poleward movement (as compared to Day -3) in both hemispheres and this is largely accounted for by horizontal advection (Figure \ref{fig:moisture_budget_-3}b). This is consistent with previous studies which have highlighted the role of horizontal advection in poleward propagation of developed BSISO phase \citep{ghatak2025northward, kottapalli2022weakening, chen2021diversity, jiang2018unified, AWM}. The stark difference on this day as compared to Day -8 is the position of the horizontal advection contribution with respect to the newly developed moisture anomaly. Indeed, now horizontal advection has a depleting effect inside the existing moisture anomaly contours and actively opposes the effect of vertical advection (Figure \ref{fig:moisture_budget_-3}d). In fact, the maintenance of the moisture anomaly is via the positive vertical advection balancing both $E-P$ (Figure \ref{fig:moisture_budget_-3}c) and horizontal advection. Inspecting the rotational and divergent winds on this day (Figure S7) we immediately notice that these winds are now orthogonal to each other with a cyclonic rotational gyre coinciding with a radial inward convergent flow which leads to the observed nature of the horizontal advection. Thus, during moisture growth horizontal and vertical advection help to build and propagate the moist envelope, while later, vertical advection maintains the moisture against depletion via horizontal advection.

With regards to the eastward extension seen over Maritime Continent on Day -8 and Day -3, we notice that horizontal advection is positive and contributes to the depletion of negative column moisture (Figures \ref{fig:moisture_budget_-3}b, \ref{fig:moisture_budget_-8}b). 
In fact, by Day -3, the negative column moisture anomalies over this region have dissipated and the moistening over this region (Figure \ref{fig:moisture_budget_-3}b) signals the imminent eastward propagation of moist envelope situated over the central Indian Ocean. Indeed on subsequent days, the eastward extension of moist envelope reaches the Maritime continent and horizontal advection contributes to both the maintenance and eastward propagation (Day 0, not shown) as noted by \citep{chen2021diversity, wei2022western, jiang2018unified}.

Taken together, we see that the moist BSISO envelope emerges near the East African sector as a thermodynamically imbalanced disturbance and develops eastward as a mixed rotational divergent intraseasonal circulation containing both eastward and westward propagating components. Its growth and translation are sustained by evolving contributions from horizontal and vertical moisture advection, accompanied by a reorganization of the rotational and divergent winds from being locally aligned toward a convergent–rotational geometry. We next examine whether this dynamical evolution is accompanied by a systematic thermodynamic adjustment toward WTG balance.

\section{Adjustment to WTG}



\begin{figure}
    \centering
    \includegraphics[width=1.\linewidth]{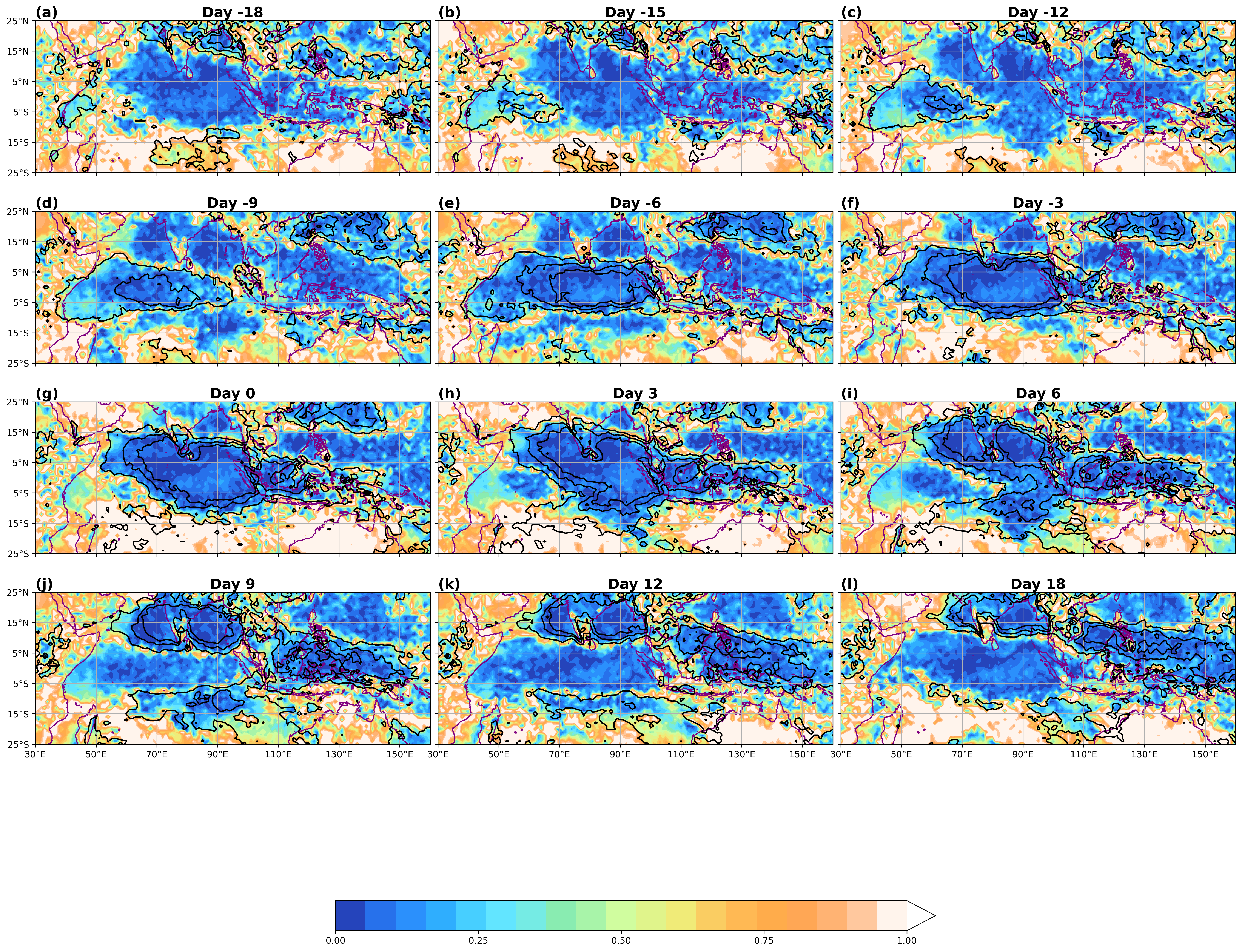}
    \caption{The validity of WTG through the different phases of BSISO. Plotted here is the deviation metric $\textnormal{D}_{\textnormal{WTG}} (\langle \omega \partial_{p} s\rangle', \langle Q_{1} \rangle')$. The contours are precipitation which is filtered in ISO band (without calculating the anomaly) (in kg m$^{-2}$ s$^{-1}$) with the solid lines denoting positive anomaly from 2.5$\times$10$^{-6}$ kg m$^{-2}$ s$^{-1}$ to 2.5$\times$10$^{-5}$ kg m$^{-2}$ s$^{-1}$. The contour interval is 1$\times$10$^{-6}$ kg m$^{-2}$ s$^{-1}$. Dry regions will not have any contours of filtered precipitation. The filtered precipitation is not tested for significance.}
    \label{fig:wtg_horizontal_main}
\end{figure}

We noted some specific aspects of WTG balance in the developing moist envelope as well as the mature dry phase in Figure \ref{fig:moist_envelope_initiation}b,d and Figure \ref{fig:rossby_kelvin_wave_components}b. A more complete assessment of spatial WTG balance as the moist phase develops over the Indian Ocean region is shown in Figure \ref{fig:wtg_horizontal_main} via the deviation metric as well as intraseasonal precipitation. This figure captures the entire wet phase of the BSISO, in particular the sequence from the very first signs of the moist envelope formation off the coast of Africa (Day -18 to Day -15), the accumulation of moisture and spread into the central Indian Ocean (Day -12 to Day -3), Day 0 showing the well-developed moisture laden envelope below India to the splitting of the intraseasonal signal into a poleward propagating gyre and an eastward extension over the Maritime Continent (which is also the start of the formation of the suppressed convection cycle off the coast of Africa, Day 3 to Day 6). One immediate thing to notice is the clear validity of WTG balance over the central equatorial Indian Ocean (50$^{\circ}$ E to 100$^{\circ}$ E) and the Maritime Continent whether there is a dry or moist phase of BSISO (except for narrow frontal regions which we discuss next). Thus, the key issue is how the newly forming moist envelope approaches a balanced state and how the transition is spatially organized.

From Day -18 to Day -15 (Figure \ref{fig:wtg_horizontal_main}a,b), we see an unbalanced signal emerging off the coast of Africa centered around 50$^{\circ}$E, 5$^{\circ}$S. As previously established, this is the developing moist envelope (see Figure \ref{fig:moist_envelope_initiation}a, Figure S8) and on its eastern edge we observe a V-shaped front (symmetric about equator with northern half oriented in a northwest-southeast configuration and the southern half oriented northeast to southwest), demarcating it from the suppressed phase south of the Indian landmass. This front is more clearly visible on Day -12 (Figure \ref{fig:wtg_horizontal_main}c), when the moist envelope has been properly established. It is interesting to note the asymmetry in the degree of WTG validity between the suppressed phase and the moist envelope, specifically, the moist envelope is still quite far from WTG balance as compared to suppressed phase whose deviation metric is close to zero. Moreover, within the moist envelope itself we notice that the eastern portion (eastward of 60$^\circ$E) is closer to WTG than the region near 40$^\circ$E off the African coast.  On Day -9 (Figure \ref{fig:wtg_horizontal_main}d), the vanguard of the front has moved across the Indian ocean reaching the western edge of Maritime Continent while maintaining the V shape. Now this front demarcates three regions of WTG balance -- the northern portion covering Indian subcontinent being the suppressed phase, a central part depicting the eastern portion of the moist envelope and a small southern hemisphere zone (again part of the suppressed system) centered at around 90$^{\circ}$E, 10$^{\circ}$S. 

By Day -9 itself, it is apparent that the developing moist envelope is adjusting to WTG balance though, along with the prominent eastern front, a lack of balance is also seen on the western edge of the moist envelope. In this context, we return to Figure \ref{fig:moisture_budget_-8}d, i.e., the vertical advection contribution to the moisture budget. As noted, vertical advection east of 70$^\circ$E contributes to eastward propagation; this suggests a mechanism whereby ascent at or just behind the non-WTG front vertically advects background moisture, favoring the incorporation of adjoining eastern columns into the developing envelope. Moving on, WTG balance is more clearly evident on Day -6 (Figure \ref{fig:wtg_horizontal_main}e), when the moist phase develops into a large-scale signal over the equator and it's deviation metric is close to zero. The front has now broken into two zonally oriented pieces (in the northern and southern hemispheres). The northern front clearly demarcates the previous suppressed phase over Indian subcontinent and the now mature moist region south of it as is also clear on Day -3 in Figure \ref{fig:wtg_horizontal_main}f. On Day 0 (Figure \ref{fig:wtg_horizontal_main}g), the mature moist envelope is about to begin its northward and eastward movement and the slanted non-WTG front extends all the way from the Arabian Sea to slightly north of the Maritime Continent. This situation persists through Day 3 and Day 6 (Figure \ref{fig:wtg_horizontal_main}h,i) and a negative moisture anomaly can be seen developing off the coast of Africa and the new suppressed cycle of BSISO begins. Here too we observe that a V-shaped front has formed between the mature moist phase and the developing negative moisture anomaly off the coast of Africa. 

The similarity between the suppressed and convective phases of the BSISO in regards to the WTG validity can also seen by comparing pairs such as Day -18 and Day 3 (similarly, Day -15 and Day 0). When either phase is mature and starts its northward propagation, the eastward extension (over Maritime Continent) which is symmetric about equator is also in WTG balance (for example, Day -15 and Day 0; Day -12 and Day 6). Thus, the moist envelope starts in an unbalanced state and attains WTG balance by the time it matures on Day 0. Thereafter, the large-scale free tropospheric circulation remains close to WTG balance, i.e., its northward propagating component and the eastward extension lie on a WTG-constrained slow manifold. In terms of precipitation, the entire sequence of maps in Figure \ref{fig:wtg_horizontal_main} shows that the front separates precipitating and non-precipitating regions. Clearly, the developing moist envelope (Day -18 to Day -9), the mature moisture laden signal (Day -6 to Day 0) and the northward and eastward WTG balanced extensions (Day 3 to Day 18) are associated with rainfall while the corresponding dry phase is devoid of any precipitation.

In all, Figure \ref{fig:wtg_horizontal_main} shows that the moist envelope does not attain WTG balance uniformly. The precursor first emerges near East Africa in a strongly unbalanced state, while the mature dry circulation is already close to WTG. As the moist envelope expands and moves eastward, its interior progressively approaches WTG balance, whereas a narrow, persistent frontal zone remains comparatively unbalanced. As we complete half of the BSISO life-cycle, i.e., by Day -6 to Day 0, most of the large-scale free tropospheric moist circulation lies close to a WTG constrained state, with departures concentrated along the evolving frontal boundary.



\subsection{Persistence and vertical structure of the front}

\begin{figure}
    \centering
    \includegraphics[width=1.\linewidth]{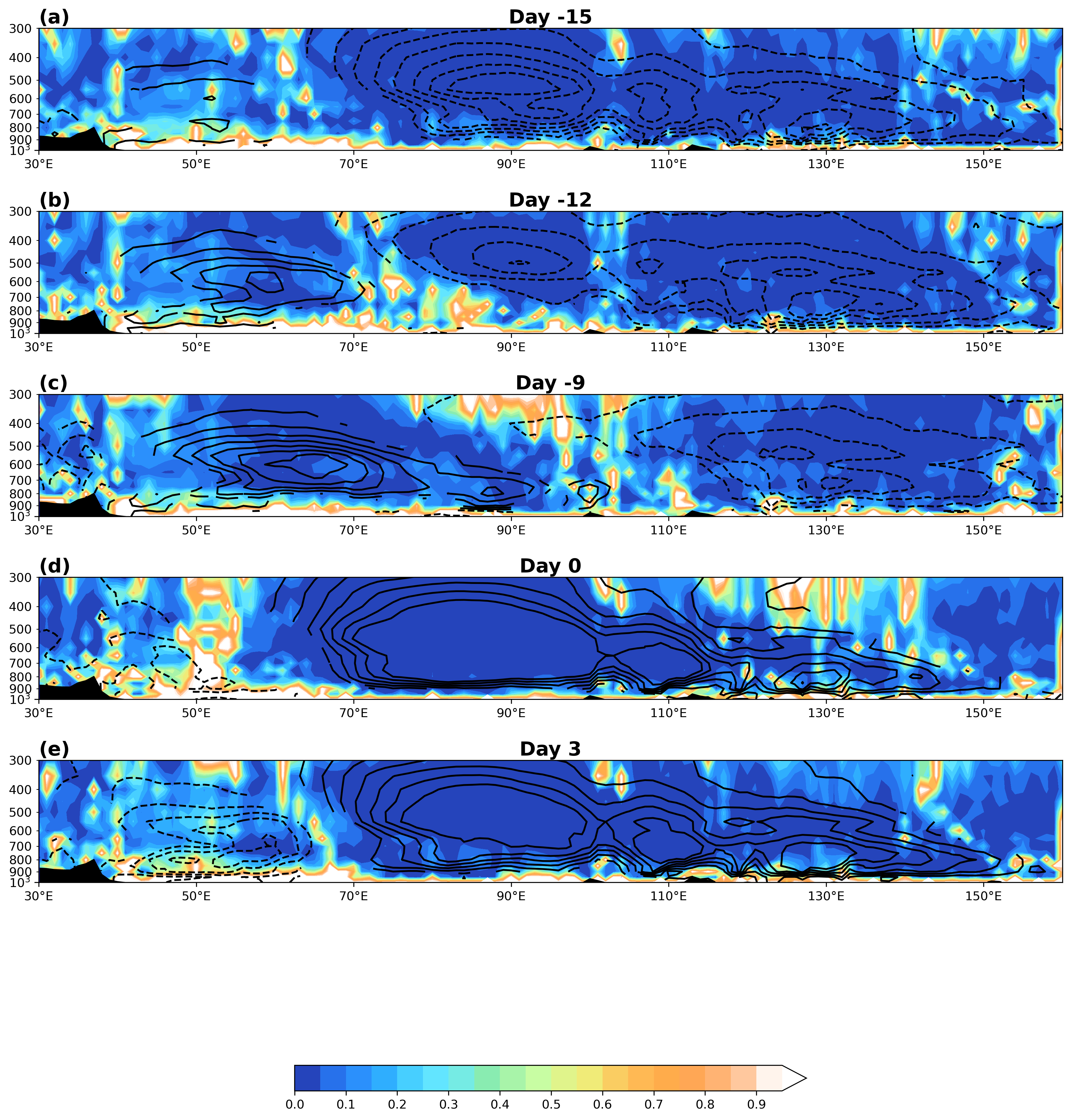}
    \caption{The vertical structure of the unbalanced front in the longitude-height plane. For select days the $D_{WTG} (\omega', \omega_{Q}' )$ is coloured along the equatorial plane. The contours are equivalent potential temperature with the same contours as in Figure \ref{fig:moist_envelope_initiation}d.}
    \label{fig:d_wtg_longitude_height}
\end{figure}
\begin{figure}
    \centering
    \includegraphics[width=1.\linewidth]{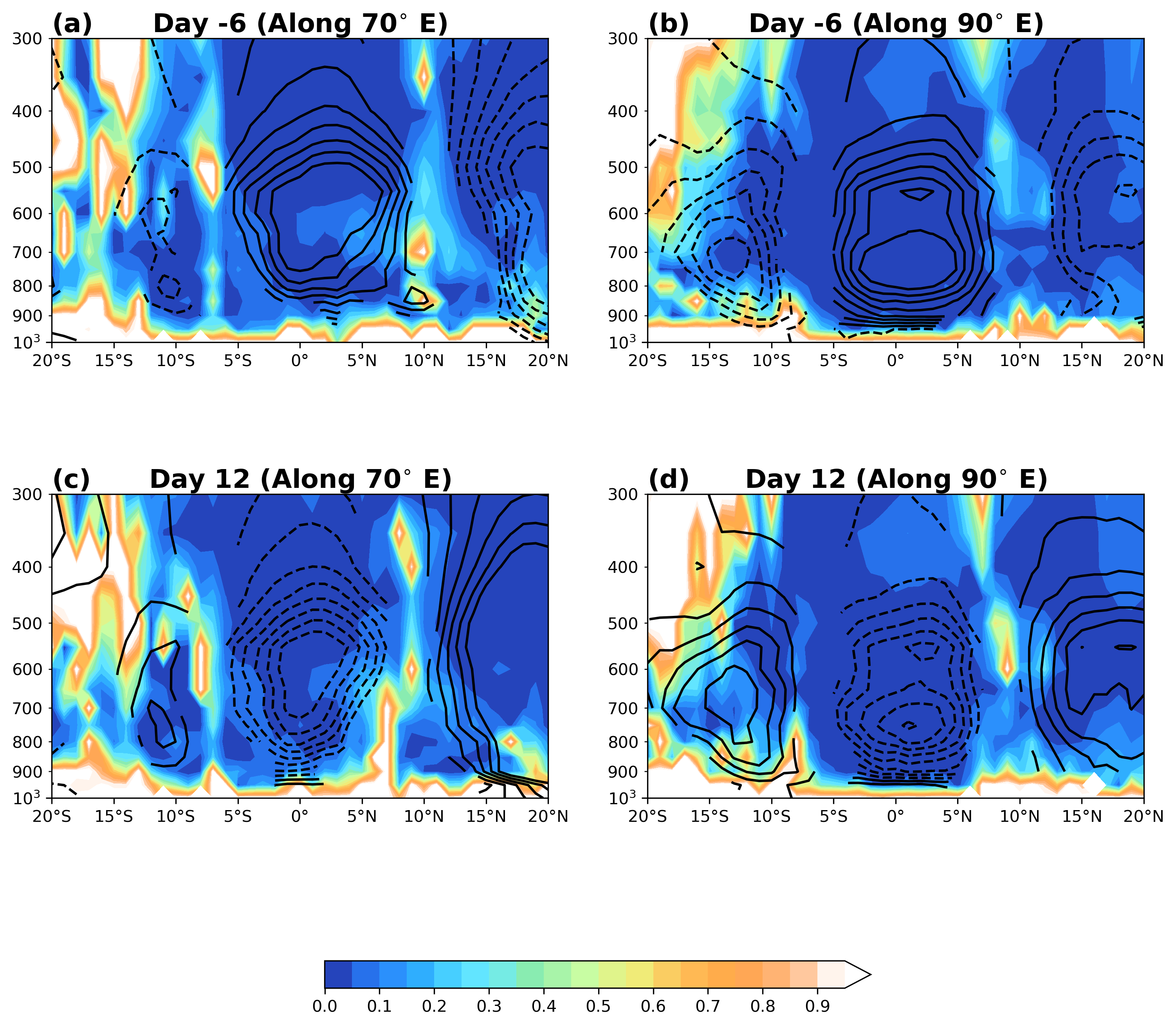}
    \caption{The vertical structure of the unbalanced front in the latitude-height plane. For Day -6 (a,b) and Day 12 (c, d), $D_{WTG} (\omega', \omega_{Q}' )$ is coloured at 70$^{\circ}$ E and 90$^{\circ}$ E, with contours showing equivalent potential temperature same as in Figure \ref{fig:d_wtg_longitude_height} }
    \label{fig:d_wtg_latitude_height}
\end{figure}

The evolution of the non-WTG front was shown in the previous section. To understand the vertical structure of the front and its evolution, we plot vertical cross section of $D_{WTG} (\omega', \omega_{Q}')$ as it provides level wise depiction of WTG balance. Figures \ref{fig:d_wtg_longitude_height} and \ref{fig:d_wtg_latitude_height} show the vertical structure of the front in longitude-height and latitude-height plane, respectively. 
As noted in Figure \ref{fig:wtg_horizontal_main}, the developing moist envelope is out of WTG balance on Day -15 (Figure \ref{fig:wtg_horizontal_main}b) and the frontal imbalance has a vertically tilted structure (Figure \ref{fig:d_wtg_longitude_height}a). 
As the moist envelope matures and grows in extent eastward, on Days -12 and -9, we see a vertically westward tilted front moving eastward and a zone of valid WTG balance forming to its west (Figure \ref{fig:d_wtg_longitude_height}b,c). The vertically tilted front which separates the extant suppressed system in the east from the moist developing region to the west also demarcates regions of descending air with negative $\theta_e$ anomalies from ascending motion with positive $\theta_e$ anomalies as seen via the contours in Figure \ref{fig:d_wtg_longitude_height}b,c. Thus, WTG adjustment advances through the column in association with a sloping moist-entropy transition. 

The mature moist system eventually adjusts to WTG balance as it reaches the central Indian ocean mirroring the previous mature suppressed system. As the moist system is propagating and strengthening, a nascent suppressed system is developing off the coast of Africa. On Day 0 (Figure \ref{fig:d_wtg_longitude_height}d), negative $\theta_e$ starts developing off the coast of Africa and the system is largely out of WTG balance. As the suppressed system matures, it too acquires a vertically westward tilted non-WTG front on its eastern edge demarcating it from extant mature moist system. On Day 3 (Figure \ref{fig:d_wtg_longitude_height}e), we have two non-WTG fronts, one in east around 150$^{\circ}$ E and one around 70$^{\circ}$ E, mirroring the horizontal picture of these fronts (Figure \ref{fig:wtg_horizontal_main}h). 

Focusing on the latitude-height plane (Figure \ref{fig:d_wtg_latitude_height}), we consider two days when the front has two nearly zonally oriented bands, i.e., Day -6 (Figure \ref{fig:wtg_horizontal_main}e) and Day 12 (Figure \ref{fig:wtg_horizontal_main}k). These days show the two opposite phases of BSISO together, specifically, when the mature phase of BSISO sits at the equator and the opposite phase sits over the Indian landmass. In Figure \ref{fig:d_wtg_latitude_height} we see that for two different latitude sections (70$^{\circ}$ E and 90$^{\circ}$ E), WTG balance is largely similar for the two days. The recently developed system (moist/dry) on the equator possesses a vertically upright structure which is demarcated by non-WTG front from the poleward phase (dry/moist) which also has a vertically upright structure. This demarcation by the non-WTG front is consistent with the nature of vertical motion anomalies in the longitude-height plane. The southward system deviates further from WTG balance in the vertical cross section which is consistent with the horizontal picture (higher $D_{WTG}$ than the northward system in Figure \ref{fig:wtg_horizontal_main}e,k). The striking similarity between Days -6 and +12, despite reversal of the moist and suppressed phases, suggests that the frontal structure is tied not to the sign of the thermodynamic anomaly but to the transition between successive BSISO circulation regimes.
The systematic invalidity of WTG below 900 hPa (i.e. in the boundary layer) present in all the vertical cross sections has been previously noted in various modeling studies \citep[see Figure 14a of][]{wei2021moisture, wolding2016vertically} and reanalysis \citep{wolding2015objective} suggesting that WTG balance holds in free lower troposphere.

The fronts seen in these different plots 
denote a region of sharp transition between various fields like precipitation, CWV and vertical motion (see also Figure S11). Precipitating fronts have been noted to form in idealized moist models \citep{frier} and have been observed on synoptic scales in observations 
as a sharp boundary in precipitation between two tropical regions having a contrasting moisture characteristics \citep{Mapes2018}. ERA5 reanalysis also captures this synoptic moist margin \citep{robinson2024synoptic} (though they define a slightly different CWV value for the demarcation of moist margin; the data captures this margin at 1$^{\circ}$ resolution giving us confidence in our depiction of non-WTG front here). Furthermore, a recent study using sounding data in western Pacific notes the importance of temperature perturbation in moist static energy (MSE) during the transition from suppressed to active phase of MJO \citep{alex2026long}. In context of WTG balance, the contribution of specific humidity perturbations to MSE is dominant and an increased contribution of temperature perturbation to MSE (comparable to moisture perturbations) should signal a departure from WTG \citep{mayta2022westward, wolding2015objective}. Hence, much like the present work, it is likely that \cite{alex2026long} also capture non-WTG behavior during a transition from the suppressed to active phase of the MJO. 

We notice that the fronts propagate as a boundary between two different BSISO systems as opposed to free-evolving fronts identified in idealized models \citep{frier} (this is more evident in Figure S9, S10). From Figure S9, the leading edge of moist region is estimated to propagate at a speed of 4 m/s while the trailing edge propagates at a speed of around 2 m/s in zonal direction (with a slowing down over the eastern India ocean and Maritime continent). The northward propagation speed of the fronts (Figure S10) is roughly the same as that of northward propagating BSISO \citep[around 1.5 m/s, ][]{kikuchi2021boreal}.  

Viewed together, the longitude–height and latitude–height sections show that the frontal \(D_{\rm WTG}\) anomaly is not merely a horizontal boundary in the composite maps. It forms a vertically coherent, often tilted transition separating deep, largely WTG balanced thermodynamic regimes. The identity of the regimes reverses through the BSISO cycle, moist versus suppressed and equatorial versus poleward, while the frontal organization persists. Thus the BSISO appears to evolve through a succession of relatively balanced large-scale free tropospheric states connected by narrow regions of thermodynamic adjustment.


\section{Discussion and Conclusions}

The composite evolution of BSISO initiation from 41 years of ERA reanalysis data suggests that the first coherent moist intraseasonal (30-70 day period) signal appears near the East African highlands in a state that is not in weak temperature gradient (WTG) balance. As the signal develops and propagates across the western and central Indian Ocean, it possesses substantial rotational and divergent contributions and contains both eastward and westward propagating components. 
The developing BSISO moist envelope is therefore a mixed rotational–divergent moist circulation whose dynamical organization evolves continuously as the envelope matures. Moisture budgets show that this evolution also involves a changing partition among physical processes. During the developing stage, horizontal and vertical advection both contribute to the growth and eastward movement of the moist envelope. Horizontal advection contributes primarily to propagation, whereas vertical advection provides the dominant positive moisture source and can also help in advancing the leading edge of the envelope. As the envelope matures, vertical advection increasingly maintains the moist core against precipitation loss and horizontal advection. This change accompanies a marked reorganization of the circulation; specifically, rotational and divergent winds evolve from a locally aligned configuration, favorable for coherent horizontal moisture transport, toward an approximately orthogonal geometry in which convergence is directed into a rotational circulation. Thus, processes contributing to moisture loading as well as the circulation evolve together as the moist envelope matures.

During the evolution of the moist envelope, there is a marked change in its thermodynamical nature. The initial East African signal is strongly non-WTG, whereas progressively larger portions of the developing moist envelope approach WTG balance. This adjustment is not spatially uniform. Instead, the mature portions of both the moist ascending circulation and the large-scale suppressed/descending circulation are close to WTG balance in the free troposphere, while the strongest departures are concentrated within a persistent frontal region separating them. Once the moist envelope is fully developed, the newly formed rotational gyre and the eastward intraseasonal extension also remain close to WTG balance. Therefore the mature BSISO appears to lie on a WTG constrained slow manifold, with slowly evolving moisture and vorticity while the free tropospheric thermodynamic response is largely slaved to diabatic heating. This perspective also changes the interpretation of the eastward extension of the BSISO. Its eastward propagating spectral signature does not require that it be regarded as a freely propagating Kelvin mode. This is consistent with the observation that the low-level tropical response to prescribed heating can have an eastward-reaching circulation under WTG without free Kelvin waves \citep{Neelin1988}. In fact, an eastward response under WTG with substantial rotational and divergent structure is possible without being naturally interpreted as free Kelvin waves \citep{Breth-Sobel}. 

A distinctive feature of the adjustment is that it is organized around a narrow and persistent non-WTG front. In map view this front delineates the developing moist ascending envelope from the large-scale descending circulation associated with the preceding BSISO phase. In vertical sections it is tilted through the troposphere and coincides with a sharp reorganization of equivalent potential temperature and vertical motion. The regimes on either side are close to WTG balance; it is the transition between them that systematically departs from the reduced thermodynamic balance. In fact, the front can possibly be regarded as an adjustment zone connecting two slowly evolving WTG states rather than the leading edge of a moisture anomaly. The frontal zone is also associated with a sharp transition in intraseasonal rainfall, suggesting a connection with observed synoptic precipitation margins \citep{Mapes2018,robinson2024synoptic} and with the precipitation fronts that arise in idealized moist relaxation models \citep{frier}. Note that the persistent lack of WTG balance in the boundary layer should be distinguished from this free-tropospheric frontal departure, since surface fluxes, turbulent mixing and other terms neglected by the simple WTG reduction are important near the surface.

We speculate that this may help explain why reproducing the BSISO remains difficult in general circulation models even though the dynamics of the mature large-scale circulation appear comparatively simple. Correct simulation may depend on representing not only the mature balanced state but also the much narrower frontal zone around which the state is established. Excessive horizontal or vertical diffusion could smear the moisture/\(\theta_e\) gradients and weaken the frontal adjustment, while biases in convection could prevent the circulation from attaining the observed WTG relationship. In a recent study \citep{ye2023evaluation}, GEFS re-forecast produces a smoother homogeneous synoptic CWV as compared to ERA5 and hence struggles to capture the bimodal CWV characteristics of \citep{Mapes2018}. Thus model fidelity may require both adequate representation of the frontal scale and an appropriate thermodynamic adjustment timescale. Thus, features of non-WTG fronts can also be incorporated into model diagnostics for the simulation of the BSISO.

In all, our results suggest that BSISO initiation involves an initial thermodynamically imbalanced moist disturbance which emerges near the western boundary of the Indian Ocean, develops into a mixed rotational–divergent intraseasonal envelope through moisture loading and circulation reorganization, and progressively approaches a WTG slow manifold. This adjustment is not uniform but is organized around a persistent, vertically tilted thermodynamic and precipitation front separating the developing moist circulation from the large-scale suppressed circulation of the preceding BSISO phase. Once adjustment is complete, both the rotational gyre and eastward intraseasonal extension remain close to WTG balance in the free troposphere. The central dynamical problem of BSISO initiation thus appears to therefore be one of understanding how moisture, convection and circulation are organized around a ``frontal boundary" and jointly grow, propagate and adjust toward a slow WTG balanced state.

\section*{Acknowledgements}
We discussed our work at length with a Large Language Model (in particular, we used GPT 5.6/6.2). The LLM helped in finding relevant references, making connections with diverse fields in tropical atmospheric science and was also used to improve the presentation of our work in this manuscript.

\section*{Conflict of interest}
The authors declare no conflict of interest.

\section*{Data availability statement}

The NOAA OLR dataset on 2.5$^{\circ}$ can be obtained from \href{https://psl.noaa.gov/data/gridded/data.olrcdr.interp.html}{https://psl.noaa.gov/data/gridded/data.olrcdr.interp.html}. ERA5 single level is available at \href{https://cds.climate.copernicus.eu/datasets/reanalysis-era5-single-levels?tab=overview}{https://cds.climate.copernicus.eu/datasets/reanalysis-era5-single-levels?tab=overview}. ERA5 pressure level is available at  \href{https://cds.climate.copernicus.eu/datasets/reanalysis-era5-pressure-levels?tab=overview}{https://cds.climate.copernicus.eu/datasets/reanalysis-era5-pressure-levels?tab=overview}. The scripts to analyze the data and plot the results are available upon requests from the corresponding author.

\bibliography{sample}

\end{document}